\documentclass[aps,prl,reprint,superscriptaddress,amsmath,amssymb]{revtex4-2}

\usepackage{graphicx}
\graphicspath{{./}{figs_prl/}{../figures/}}
\usepackage{amsmath}
\usepackage{amssymb}
\usepackage{bm}

\newcommand{\lb}{\ell_B}
\newcommand{\om}{\omega}
\newcommand{\Om}{\Omega}
\newcommand{\ph}{\varphi}
\newcommand{\colw}{3.35in}

\begin{document}

\title{Real-Time Graviton Spectroscopy by a Dipolar Quench}

\author{Zi-Xiang Hu\thanks{zxhu@cqu.edu.cn}}
\email{zxhu@cqu.edu.cn}
\affiliation{Department of Physics and Chongqing Key Laboratory for Strongly
Coupled Physics, Chongqing University, Chongqing 401331, China}

\date{\today}

\begin{abstract}
The fractional quantum Hall graviton---the long-wavelength spin-2 mode of a
liquid with a guiding-center metric---has been reported only as frequency-domain
peaks, their chirality assigned by polarization selection rules. We show that a
single weak quench turns the real-time dynamics of a rapidly rotating dipolar
Laughlin liquid into a graviton spectrometer.
The tilt of the dipoles enters the interaction linearly in $\sin^2\theta$, and
an exact identity reduces its only state-dependent part to a pure $d$-wave
vertex: releasing the tilt is a spin-2 impulse by construction, not by
approximation. Because the post-quench Hamiltonian is the untilted one at any
starting angle, the tilt sets the weights but cannot move the lines. At
$\nu=1/3$ the Loschmidt echo resolves the spin-2 spectral function line by
line; its dominant line is carried by a single $\mathbf q=0$ eigenstate, and
no resolved peak appears at half the graviton frequency. The readout needs
only a rotated polarization axis and a time-resolved quadrupole moment---no
special initial state, polarization-resolving optics, or inter-Landau-level
excitation---and extends to quantum Hall liquids with a tunable two-body
anisotropy.
\end{abstract}

\maketitle

\begin{figure}[t]
\includegraphics[width=\colw]{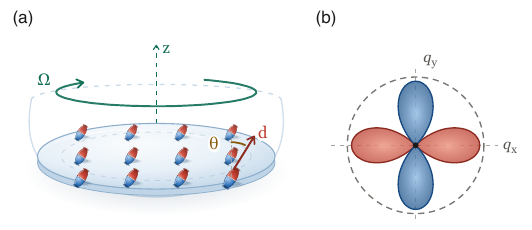}
\caption{\label{fig:setup} (a) Dipoles in a quasi-two-dimensional trap rotating
about $z$; the polarizing field sets $\hat{\mathbf d}$ at an angle $\theta$
from the rotation axis, and the quench rotates $\hat{\mathbf d}$ to
$\theta=0$. Rotation, not a magnetic field, supplies the flux that places the
gas in the lowest Landau level. (b) Angular dependence of the spin-2 vertex,
$\propto\cos2\ph_q$ at fixed $|\mathbf q|$; the dashed circle is the isotropic
limit.}
\end{figure}

\begin{figure}[t]
\includegraphics[width=\colw]{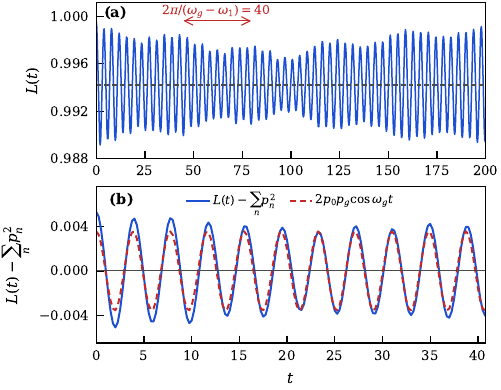}
\caption{\label{fig:Lt} Loschmidt echo of the same quench. (a) $L(t)$ over
$t\in[0,200]$; the dashed line is the mean $\sum_np_n^2=0.994\,234$ and the
arrow marks the beat period $2\pi/(\om_g-\om_1)=40.0$ of the graviton and
$\om_1$ lines. (b) The same
trace with the mean removed, over one beat period; the dashed curve is the
graviton term $2p_0p_g\cos\om_gt$ alone.}
\end{figure}

A fractional quantum Hall (FQH) liquid \cite{laughlin1983} is a topological
phase with a geometry. Even when the Hamiltonian is rotationally invariant, the
guiding-center metric of its ground state can be anisotropic
\cite{haldane2011,qiu2012}. Its long-wavelength spin-2
excitation---the graviton, or nematic mode---is the sharpest dynamical
signature of that geometry; inelastic light scattering has resolved the
collective modes of the $\nu=1/3$ liquid since the 1990s
\cite{pinczuk1993}. Theory has reached the mode through the single-mode
approximation
\cite{girvin1985,gmp1986,qiu2013,nguyen2022multi,yang2012model}, chiral-mode,
bimetric, and
microscopic geometric descriptions
\cite{liou2019,wangyang2023,wang2022,balram2024,boyang2025}, and geometric
quenches \cite{liu2018,lapa2019}; polarized Raman scattering was proposed as a
spin probe \cite{nguyen2021}.
Circularly polarized Raman found
evidence for a chiral graviton at $\nu=1/3$ in GaAs \cite{liang2024} and has
since resolved several modes, including opposite chiralities at $\nu=2/7$
\cite{yang2026parton}. These experiments
measure a frequency-domain spin-2 correlator: the polarization rule assigns
the chirality, while each mode is identified by its energy, narrow line, and
temperature and filling dependence. A time-domain measurement is more direct:
it
returns the spin-2 spectral function as a list of frequencies, the route quench
protocols have taken in other correlated and topological systems
\cite{eisert2015,mitra2018,caio2015}. Quenches of the band mass or of the
metric have driven the mode in bilayers \cite{liu2021quench} and been proposed
as a probe of chiral gravitons on the lattice \cite{xavier2025}. Laser driving
near the Landau-level gap can populate quadrupole states once inter-Landau-level
scattering is retained \cite{kirmani2026}, within a two-Landau-level truncation
and a frequency-domain structure factor. In a single
Laughlin layer the quench operator itself must be spin-2, or the time signal
mixes channels.

Ultracold gases are the natural setting: interactions are tunable, dynamics is
resolved in real time \cite{bloch2012}, and a minimal FQH liquid has been
assembled \cite{leonard2023}. A dipolar Laughlin liquid supplies such an
operator by construction; its quench dynamics resolves the lines one by one.

\emph{Model.}---We consider a quasi-two-dimensional gas of $N$ dipoles of
moment $d$, rotated at angular velocity $\Om\hat z$
\cite{lahaye2009,baranov2012}, with the dipole axis
$\hat{\mathbf d}=(\sin\theta,0,\cos\theta)$ set by a polarizing field. The
interaction
\begin{equation}
V_{\rm dd}(\mathbf r)=\frac{d^2}{r^3}\left[1-3(\hat{\mathbf d}\cdot
\hat{\mathbf r})^2\right]
\label{eq:Vdd}
\end{equation}
is singular at $r\to0$, the cutoff being the transverse width of the layer.
Rotation, not a magnetic field, supplies the flux
\cite{cooper2008,fetter2009,dalibard2011,cooper2013}, leaving the flux and the
direction of $\hat{\mathbf d}$ as independent knobs. In the co-rotating frame
the Coriolis force replaces the Lorentz force, so the neutral gas acquires
Landau levels; at fast rotation the interaction selects the FQH liquid. A
$\nu=1/3$ Laughlin state was predicted for dipolar fermions
\cite{cooper2001,baranov2005,qiu2011}. Synthetic gauge fields \cite{lin2009},
geometric squeezing into the lowest Landau level \cite{fletcher2021}, and a
two-fermion Laughlin state in a rotating tweezer \cite{lunt2024} bring that
regime within experimental reach. Projecting $V_{\rm dd}$ onto that level and
integrating out the transverse profile gives
\cite{qiu2011,hu2018,wang2012}
\begin{equation}
V(q;\theta)=\cos^2\theta\,V_z(q)+\sin^2\theta\,V_x(q),
\label{eq:Vtheta}
\end{equation}
with
\begin{align}
V_z(q)&=P(2-3F)\,e^{-q^2/2},\\
V_x(q)&=P(-1+3F\cos^2\ph_q)\,e^{-q^2/2},
\end{align}
$P=4\sqrt{\pi/2}/(3q_t)$, $F=\sqrt\pi\,x\,{\rm erfcx}(x)$,
$x=q_tq/\sqrt2$, and $q_t$ the layer thickness in units of $\lb$. The
$\cos2\ph_q$ harmonic is exact for any $F(x)$; the thin-layer limit
$F\simeq\sqrt\pi x$ ($q_t=0.01$) only fixes its radial envelope, so the
anisotropic part is $\propto q\cos2\ph_q$. The Haldane pseudopotentials
of $V(q;0)$ are
$V_1=9.32$, $V_3=2.39$, $V_5=0.62$, i.e.\ $V_3/V_1=0.26$ vs.\ $0.63$ for
Coulomb (Supplemental Material, Fig.~S1), a soft hierarchy stabilizing the
Laughlin liquid at $\nu=1/3$ \cite{qiu2011}.

\emph{Selectivity of the quench.}---A pure spin-2 quench operator must come
from the interaction itself; the dipolar one does.
Because Eq.~\eqref{eq:Vtheta} is linear in $s=\sin^2\theta$, the many-body
Hamiltonian on a fixed geometry is $H(\theta)=(1-s)H_z+sH_x$. Decomposing the
difference into angular harmonics of $\ph_q$ gives
\begin{equation}
V_x-V_z\propto\Big[-3+\tfrac92 F+\tfrac32 F\cos2\ph_q\Big]e^{-q^2/2}.
\label{eq:decomp}
\end{equation}
The split is exact: the $s$-wave term is $-\tfrac32$ times the bracket $2-3F$
of $V_z$. Hence $V_x=-\tfrac12V_z+V_d$, with
$V_d\propto F(x)(q_x^2-q_y^2)/q^2$ the pure spin-2 vertex. The Hamiltonian is
then $H(\theta)=(1-\tfrac32s)H_z+sH_d$. A tilt does exactly two things: it
rescales the isotropic interaction by a pure number, leaving every eigenstate at
fixed $\theta$ intact, and it adds one spin-2 term.
Releasing the tilt from $\theta_i$ to zero is thus a spin-2 quench of strength
$\lambda=s_i/(1-\tfrac32s_i)$, an impulse in one angular harmonic and nothing
more.
Because
$q_x^2-q_y^2\propto\cos2\ph_q$, $V_d=\tfrac12(\hat O^{(+)}+\hat O^{(-)})$ is the
linearly polarized combination of the two chiral channels. The Laughlin
correlations annihilate $\hat O^{(-)}$ \cite{liou2019}, so the vertex couples
predominantly to the $m=-2$ chirality. Circularly polarized
light instead separates the two chiralities by the photon spins it transfers
\cite{liang2024,yang2026parton}. Operator-level selection alone is not a
chirality measurement: the tilt quench supplies a Hermitian, linearly
polarized vertex, whereas chirality resolution uses the circularly polarized
pair operators of Raman response, which can separate the two channels even on
a torus \cite{liou2019}. At the
working angle $\theta_i=20^\circ$ the quench is weak, with the ground-state
population $p_0=0.9971$. Figure~\ref{fig:setup} shows the geometry and the
four-lobed vertex that the quench applies.

\begin{figure*}[t]
\includegraphics[width=\textwidth]{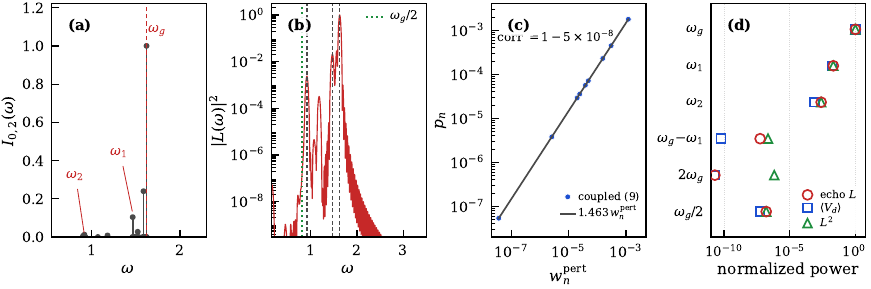}
\caption{\label{fig:echo} Weak anisotropy quench of the $N=9$ dipolar liquid.
(a) Spin-2 spectral function $I_{0,2}(\om)$, normalized to its maximum;
dashed lines mark
$\om_g=1.6212$ and the two further lines used below, $\om_1=1.4642$ and
$\om_2=0.9182$. (b) Fourier spectrum of the Loschmidt echo over
$t\in[0,200]$ (Hann window, $8\times$ zero padding, normalized to its
maximum); the dashed lines are the frequencies of (a), and the dotted line
marks $\om_g/2$, where no resolved peak appears. (c) Exact quench weights $p_n$
against the first-order prediction for the nine states coupled at first order
in the tilt; the line is $1.463\,w_n^{\rm pert}$. (d) Normalized Fourier power at
the six target frequencies for $L$, $\langle V_d\rangle$, and $L^2$, each
channel normalized to its own $\om_g$ line.}
\end{figure*}

We work at $\nu=1/3$ with $N=9$ fermions on a square torus of $N_\phi=27$ flux
quanta \cite{cooper2008,fetter2009,dalibard2011,cooper2013}, in the $K_y=18$
sector ($K_y=\sum_j j\bmod N_\phi$), one of three degenerate zero-mode
sectors. We diagonalize $H(0)$ there and evolve
$|\psi(t)\rangle=\sum_n c_ne^{-iE_nt}|n\rangle$ with
$c_n=\langle n|\psi_0\rangle$, retaining the lowest $k=200$ eigenstates
($99.98\%$ of the initial norm); $k=1000$ leaves all strong-line frequencies
unchanged to numerical precision (Supplemental Material, Sec.~S2). A Ramsey
sequence reads out the Loschmidt echo
\cite{polkovnikov2011,heyl2018,silva2008}
$L(t)=|\langle\psi_0|\psi(t)\rangle|^2$. Its content is fixed by the populations
$p_n=|c_n|^2$ alone, with $p_0=0.9971$ dominating:
\begin{equation}
L(t)=\sum_n p_n^2+2\sum_{n<m}p_np_m\cos[(\om_m-\om_n)t],
\label{eq:Lexpand}
\end{equation}
the pairs $(0,n)$ contribute lines at the eigenvalues themselves, with
amplitudes $p_0p_n$. The echo is thus a spectrometer whose response is set by
the spectrum it measures, not by the drive: one diagonalization supplies both
frequencies and amplitudes. The quench gives access to the spin-2 spectral
function
\begin{equation}
I_{0,2}(\om)=\sum_{n>0}w_n^{(d)}\,\delta(\om-\om_n),
\label{eq:I02}
\end{equation}
with $w_n^{(d)}=|\langle n|H_d|0\rangle|^2$ and $\om_n=E_n-E_0$; the echo
amplitudes $2p_0p_n\propto w_n^{(d)}/\om_n^2$ track $I_{0,2}$ over the clustered
lines, the factor $\om_n^2$ being known and removable (Sec.~S3). Its dominant
line sits at
\begin{equation}
\om_g=1.6212,\qquad w_g^{(d)}=0.2340 ,
\label{eq:wg}
\end{equation}
accompanied by a cluster at $1.5868$, $1.5213$, and $1.4642$, four to forty
times lighter. These are discrete finite-size lines; their relation to a
thermodynamic spin-2 continuum is not determined here.

Figure~\ref{fig:Lt} shows the trace itself. It oscillates about the mean
$\sum_np_n^2=0.994\,234$ with the period $2\pi/\om_g=3.876$ of the graviton
line, and its envelope is a superposition of graviton--cluster beats:
$2\pi/(\om_g-\om_1)=40.0$ for the $\om_1$ line, and $182$ for the
second-strongest line at $1.5868$, which sets the visible slow modulation. The excursion exceeds the single-graviton
amplitude $2p_0p_g=3.6\times10^{-3}$ because at the turning points all nine
coupled states add in phase; this is why the raw amplitude is not the spectrum
and its Fourier decomposition is.

\begin{figure}[t]
\includegraphics[width=\colw]{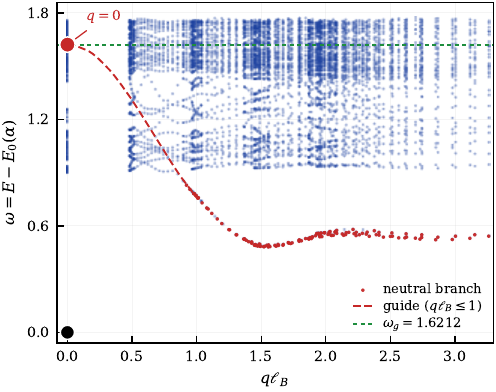}
\caption{\label{fig:level} Momentum-resolved spectrum of the same $N=9$,
$N_\phi=27$ liquid at $\theta=0$: the lowest 30 states of each
magnetic-translation sector at 13 skew angles
$\alpha=60^\circ$--$120^\circ$, every level drawn at the momentum of its sector.
The green dashed line is the quench frequency $\om_g=1.6212$.
Exactly one level lies on it---the $\mathbf q=0$ state, marked in red; the
black dot is the ground state. The red dashed curve is a guide to the eye for
the neutral branch at $q\lb\le1$, and the red points mark its resolved part
at larger momentum, down to the minimum $\om\simeq0.48$.}
\end{figure}

Figure~\ref{fig:echo}(b) is that decomposition; panel (a) gives $I_{0,2}$
for the same quench. Every line of (a) reappears in (b) at the same
frequency, with amplitude $p_0p_n$, and (b) holds no resolved line that (a)
lacks; the power ratios follow once the coherent sum of nearby pairs is
included (Sec.~S4).
This is a constructive consequence of $V_x=-\tfrac12V_z+V_d$: the scalar part
commutes with $H(0)$, so the quench and the spectral-function probe share the
same matrix elements. The agreement verifies the line assignment; the
$\mathbf q=0$ weight (Fig.~\ref{fig:level}) identifies the level and the tilt
scan below checks the scaling.

The weights show how selective the quench is. First-order perturbation theory in
the tilt gives
$w_n^{\rm pert}=s_i^2|\langle n|(H_x-H_z)|0\rangle|^2/\om_n^2$. Only nine of
the retained 200 eigenstates are coupled at first order in the tilt. Their exact $p_n$ fall on one
straight line through the origin
[Fig.~\ref{fig:echo}(c)]. The slope is $p_n/w_n^{\rm pert}=1.463$ (spread
$1.1\%$), within $0.6\%$ of the kinematic factor $(1-\tfrac32s_i)^{-2}=1.471$
at $\theta_i=20^\circ$, implied by the rescaling in $H(\theta)$; the
correlation with $w_n^{\rm pert}$
is $1-5\times10^{-8}$, with $w^{(d)}$ it is $0.9996$. The other 190 excited
states stop at $p_n\leq8\times10^{-7}$, more than three orders of
magnitude below the graviton. The quench connects the ground state to the
excited states through the spin-2 channel and, to that accuracy, through
nothing else. The converged
$k=1000$ basis adds six further lines above $w^{(d)}=1.6\times10^{-3}$
(strongest at $\om=1.8327$, $p=8.6\times10^{-5}$) without shifting any
strong-line frequency.

The angle of release is a dial, not a constraint. The final Hamiltonian is
$H(0)$ for every $\theta_i$, so the line positions are eigenvalues of that one
operator and cannot move; only the weights respond. Sweeping $\theta_i$ from
$5^\circ$ to $50^\circ$ at $N=9$ leaves the echo peak within one Fourier bin
($3.9\times10^{-3}$) of $\om_g$, while $p_g$ grows by nearly four decades between
$5^\circ$ and $35^\circ$, following
$p_g\propto s_i^2(1-\tfrac32s_i)^{-2}$---essentially $\sin^4\theta_i$ while
the quench is weak. The line shape holds as well: the correlation between
$p_n$ and $w_n^{\rm pert}$ stays above $0.9995$ up to $40^\circ$; beyond that it
degrades, and where the $k=200$ basis keeps less than $99.5\%$ of the norm the
weights are lower bounds. What bounds the angle is the liquid, not the protocol. In the
$K_y=18$ ground-state sector the neutral gap $\Delta=E_1-E_0$ falls from $0.492$
at $\theta=0$ to $0.013$ at $53^\circ$, and between $53^\circ$ and $54^\circ$
the squared overlap with the untilted Laughlin state vanishes and the gap
reopens. Fig.~S2 of the Supplemental Material maps this window; Fig.~S8
collects the quench signal across it. $20^\circ$ is simply where the echo is
deep enough to read and the linear response still holds.

Three readouts---the echo $L$, the quadrupole expectation
$y_d(t)=\langle V_d\rangle_t$, and $L^2$---are governed by the same
elementary energy differences. $L$ resolves ground-state lines
$\{\om_n\}$ and beats $\{\om_n-\om_m\}$ through
Eq.~\eqref{eq:Lexpand}; $y_d$ carries the same differences weighted by
$V_d$ matrix elements; $L^2$ adds second harmonics $\{2\om_n\}$ together
with sum--difference combinations. Figure~\ref{fig:echo}(d) checks the
six target frequencies in all three channels. The largest beat carries below
$3\times10^{-7}$ of the $\om_g$ line, so the dense level structure behind the
graviton does not contaminate the measurement.

For $L$ and $y_d$ the half-frequency exclusion is structural rather than a
null measurement of a predicted line: the allowed frequencies are energy
differences, and neither a low-lying spin-2 state nor a pair difference sits
at $\om_g/2$. In $L^2$ the same conclusion is a numerical check, since
sum--difference combinations could in principle generate $\om_g/2$; no
resolved peak appears there either. The residual power at $0.8106$ is
$1.6\times10^{-7}$ in the echo, more than three orders of magnitude below the
weakest resolved line. The residual is consistent with spectral leakage: over
eighteen combinations of window function, observation time, and zero padding
the half-frequency power never exceeds $3.9\times10^{-4}$, the worst case being
a rectangular window at half the observation time, and no combination produces
a resolved peak at $\om_g/2$.

Half-frequency modulations reported in quasihole and geometric quenches
\cite{han2022,liu2018} are consistent with tracking the quadrupole orientation
of those protocols rather than a bulk spin-2 excitation: the nearest level to
$0.8106$ carries no spin-2 weight to numerical precision. The null search holds
for $N=6$--$10$, where the reported window gives at most $1.6\times10^{-7}$.

The echo measures a frequency, not the identity of the mode. The
momentum-resolved spectrum supports that assignment. Figure~\ref{fig:level}
shows the low-lying levels of each magnetic-translation sector at 13 skew
angles, tracing a finite-size neutral branch from the roton region toward
$\mathbf q=0$. One level lies at $\om=1.6212311518$, equal to $\om_g$ of
Eq.~\eqref{eq:wg} to numerical precision---a subsector identity, not an
independent check (Sec.~S7). Its neighbours lie $0.0084$ and $0.0224$ away, so
the assignment rests on the weight below, not on proximity. A direct
matrix-element calculation gives
$|\langle0|H_d|g\rangle|^2=0.234041136$, matching the quench weight
$w_g^{(d)}=0.234041152$ to $7\times10^{-8}$ relative accuracy and closing the
frequency--state--spin-2 identification. A $5^\circ$ skew moves the
$\mathbf q=0$ level by $8\times10^{-4}$ and destroys the coincidence. The levels below
disperse to $\om\simeq0.48$ at $q\lb\simeq1.55$, placing the identified state at
the long-wavelength end of the magnetoroton-bearing branch
\cite{girvin1985,gmp1986}, not its minimum. This supports, but does not by
itself establish, the energy or linewidth of a thermodynamic mode.

The signal is a density anisotropy: $L(t)$, by Ramsey interferometry, and
$\langle V_d\rangle$, the cloud quadrupole, carry the same lines
[Fig.~\ref{fig:echo}(d)], with no polarization-resolving optics; such dynamics
has been resolved on simulators \cite{bernien2017}. Restoring
units with $d^2=\mu_0\mu^2/4\pi$ and $\lb=(\hbar/m\Om)^{1/2}$,
Dy and Er at $\Om/2\pi=10$--$100$ Hz and $q_t=a_z/\lb=0.01$--$0.05$ give
$E_d/k_B=0.07$--$20.8$ nK, hence $T_{\rm phys}\simeq0.073$--$22.5$ s,
$t_{\rm rot}\ll1.4$--$436$ ms and $10^{-3}$ anisotropy resolution (Sec.~S11).
These are windows, not an apparatus; in cold atoms, FQH states have been
assembled with synthetic gauge fields \cite{leonard2023}.

Rotating the azimuth of the polarizing field at $\Om_d$ rather than tilting
it makes the vertex $\propto\cos2(\ph_q-\Om_dt)$: only one of its two circular
components is resonant, so the sense of rotation selects which chiral channel
is driven. Because the vertex carries $2\Om_d$, the
resonance sits at $\Om_d=\om_g/2\simeq0.81$. The echo readout itself remains
chirality-blind; a chirality-resolving probe is a
separate ingredient: the circularly polarized pair operators used in
Raman response distinguish the two channels on square and hexagonal tori
\cite{liou2019}; applied to the untilted dipolar ground state they leave a
$15{:}1$ weight ratio at $\om_g$ (Sec.~S9).

Beyond Eq.~\eqref{eq:decomp}, the readout applies to any FQH liquid with a
tunable single-$d$-wave anisotropy; no cold-atom FQH liquid supplies such a
knob yet. The strongest line is not size-invariant; its cluster weight center
varies between $1.5239$ and $1.6010$
over $N=6$--$9$ at fixed $k=200$ (Sec.~S6), three times the $0.026$
shift that raising the cutoff to $k=1000$ produces at $N=9$; that shift is not
measured at the other sizes, so no thermodynamic $q\to0$ energy is
extrapolated. The
single-$\mathbf q=0$ assignment is made at $N=9$; repeating the
momentum-resolved search at $N=10$ returns one level within $10^{-6}$ of
$\om_g$, again in the $\mathbf q=0$ sector (Secs.~S6 and S7, Table~S5).

One harmonic reads out the spin-2 spectrum: an exact identity makes
the quench a spin-2 impulse whose echo supplies frequencies and weights;
four decades of signal leave eigenvalues unchanged. Unlike light scattering
\cite{liang2024,yang2026parton}, no equilibrium peak is fitted; lattice stress
tensors \cite{xavier2025} extend it to fractional Chern insulators
\cite{long2026fci,shen2026moire}.

\begin{acknowledgments}
This work was supported by the National Natural Science Foundation of China
under Grants No.~12474140 and 12547101, and by the Fundamental Research Funds
for the Central Universities under
Grant~Nos.~\mbox{2025CDJ-IAISYB-029} and \mbox{2026CDJZKPT-10}.
\end{acknowledgments}

The data supporting this article are available at \mbox{Zenodo}, \url{https://doi.org/10.5281/zenodo.24915450}.
\section{Tool use}
The AI tool (WorkBuddy) was used to assist with manuscript language typesetting and polishing, checking references and  plotting figures.
\bibliography{refs}

\end{document}